\documentclass{aastex701}

\usepackage{hyperref}

\begin{document}

\title{FOLKLORE: Detection of Star-Forming Clumps in Photometric Multi-Band Data Cubes}

\author[orcid=0000-0001-6687-0402,sname='Wille']{Andressa Wille}
\affiliation{Instituto de Física, Universidade Federal do Rio Grande do Sul, Porto Alegre, RS 90040-060, Brazil}
\email[show]{andressa.wille@ufrgs.br}

\author[orcid=0000-0001-7207-4584, gname='Rafael',sname='S. de Souza']{Rafael S. de Souza}
\affiliation{Centre for Astrophysics Research, University of Hertfordshire, College Lane, Hatfield, AL10 9AB, UK}
\affiliation{Instituto de Física, Universidade Federal do Rio Grande do Sul, Porto Alegre, RS 90040-060, Brazil}
\affiliation{Department of Physics \& Astronomy, University of North Carolina at Chapel Hill, NC 27599-3255, USA}
\email{rd23aag@herts.ac.uk}

\author[orcid=0000-0003-3220-0165,gname='Ana L.',sname='Chies-Santos']{Ana L. Chies-Santos}
\affiliation{Instituto de Física, Universidade Federal do Rio Grande do Sul, Porto Alegre, RS 90040-060, Brazil}
\email{ana.chies@ufrgs.br}

\begin{abstract}

Star-forming clumps are compact, bright regions of intense star formation found in galaxies across cosmic time, tracing where and how stars form. High spatial resolution and wide wavelength coverage enable these structures to be resolved and studied across dozens of photometric filters. 
In this work, we present \textsc{folklore} (Finding Overdensities and Luminous Knots via LOcal contRast Estimation), a Python package for detecting star-forming clumps in photometric data cubes. The workflow consists of two main stages: detecting clumps in each filter through local contrast maps; and combining the detections across filters into a final sample of clumps, which then have their photometry measured.
The package was tested on jellyfish galaxies observed by the Hubble and James Webb space telescopes. It is released under an MIT license and is available on \href{https://github.com/AndressaWille/folklore}{GitHub} with a Jupyter tutorial notebook. The version used for this publication (v0.1.3) is archived on
\href{https://doi.org/10.5281/zenodo.23668707}{Zenodo}.

\end{abstract}


\section{Introduction}

Star-forming clumps are sub-kiloparsec regions of intense star formation, reaching stellar masses up to $10^8 M_\odot$ \citep{delavega2026}, observed in galaxies from the local Universe to high redshift \citep[e.g.,][]{adams2025, messa2024}. They are especially prominent in galaxies at cosmic noon \citep[e.g.,][]{shibuya2016}, and are also found in environments where star formation is triggered by external processes, such as ram pressure stripping \citep{poggianti2019} or mergers \citep{elmegreen2021}. 

Several methods have been used to identify clumps in galaxy images, such as the detection of local peaks using DAOStarFinder and similar tools \citep[e.g.,][]{thilker2022}, or the isolation of small-scale structures by suppressing large-scale features through Fourier transformation or Gaussian smoothing \citep{sattari2023, delavega2026, kalita2025}. The hierarchical segmentation in dendrograms performed by the \textsc{astrodendro} package is also common in the literature \citep[e.g.,][]{giunchi2023-1, lassen2025}.

In this study, we present a different method. Clumps have complex shapes and their morphology changes across different photometric filters. This is important because there are many telescopes and photometric surveys with a wide range of filters available, and this number will continue to grow in the coming years, as will the resolving power of these instruments. Datasets from the Hubble Space Telescope (HST) and the James Webb Space Telescope (JWST), for example, provide observations in dozens of filters. 
Combining the multi-band information can improve the robustness of clump detection and allows the measurement of consistent photometry for spectral energy distribution (SED) fitting. Therefore, we present \textsc{folklore} (Finding Overdensities and Luminous Knots via LOcal contRast Estimation), a Python package for detecting star-forming clumps in multi-band photometric data cubes. It was designed to work on data cubes produced by \textsc{lightstack} \citep{wille2026}, but it may work on any data cube with dimensions (filter, $y$, $x$) and World Coordinate System (WCS) information.

\section{Pipeline overview}

\begin{figure*}[ht!]
\plotone{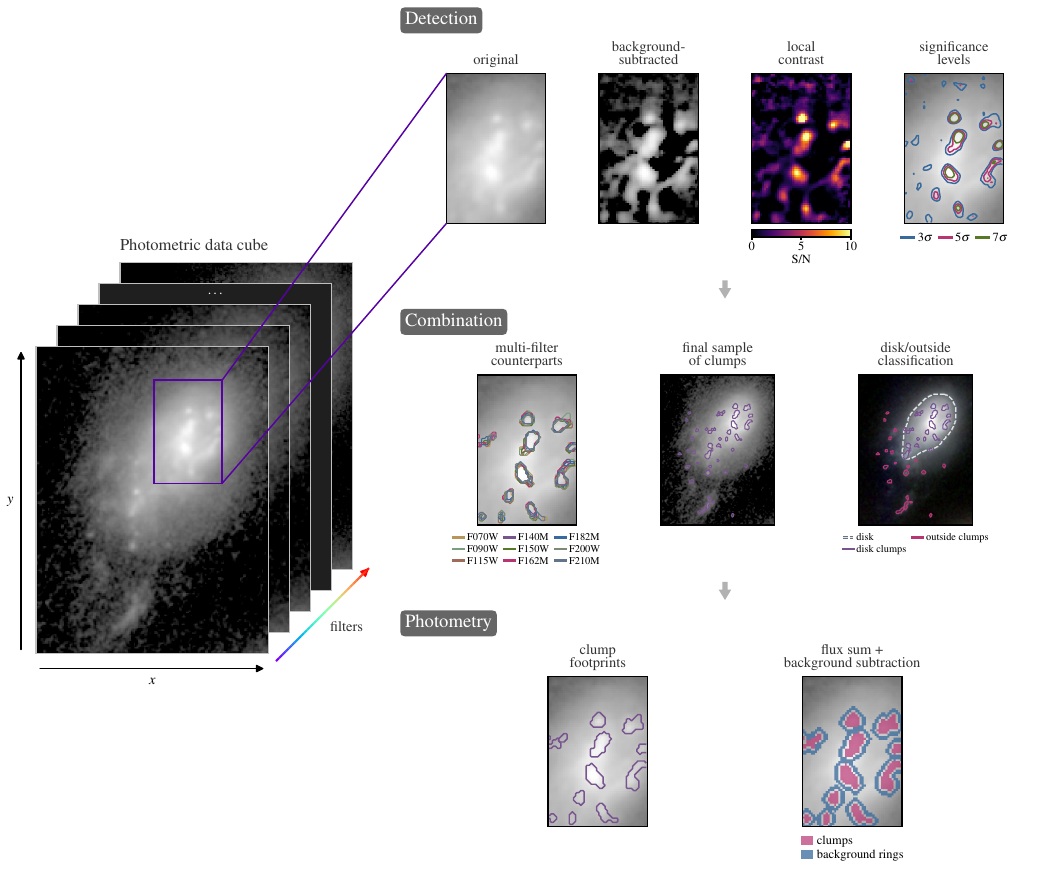}
\caption{Workflow of \textsc{folklore}, illustrated with JWST/NIRCam images of a jellyfish galaxy in Abell 2744. Detection in each filter: each filter of the data cube is background subtracted and normalized by the local noise map to generate a contrast map, which highlights local overdensities. Then, clump candidates are selected above different contrast thresholds. Combination: detections that overlap in different filters are combined into multi-filter counterparts, resulting in the final sample of clumps. The clumps are then classified as belonging to the galaxy disk or lying outside it (in this case, in the tail of the jellyfish galaxy). Photometry: in each filter, the flux of each clump is the sum of the pixels inside its mask, after subtracting the local background measured in a ring around it.
\label{fig:workflow}}
\end{figure*}

The \textsc{folklore} pipeline is summarized in Figure \ref{fig:workflow}. Clumps are first detected in each filter of a PSF-matched data cube, and the detections are then combined into a final sample of clumps, whose photometry is measured in every filter. The final clumps are stored in pixel and sky coordinates, so their photometry can be measured on any data cube with WCS information, such as images from other instruments or with different pixel scales. In addition to the main functions, the package also provides diagnostic plots for every step.

\subsection{Detection in each filter}

First, the data cube is collapsed and two masks are defined by thresholding the smoothed collapsed image at two percentiles: the galaxy region, in order to ignore areas far outside the galaxy, and the bright central region. These percentiles are chosen by the user and can even be the same, if the user prefers. 

In each filter, the background is estimated and subtracted from the image. The local noise is computed as the square root of the running median of the squared residuals, and the local contrast map is defined as

\begin{equation}
C = \frac{I - B}{\sigma_\mathrm{local}},
\end{equation}
where $I$ is the image, $B$ the background, and $\sigma_\mathrm{local}$ the local noise. This approach highlights compact structures over the smooth light distribution of the galaxy.

Pixels above a local contrast threshold are selected as clump candidates. Different thresholds can be used in the galaxy regions defined by the two percentiles. Since the central region is generally brighter and the outermost part of the galaxy is fainter, different values may be needed to identify the clumps in these areas. However, the user can also set the same value for both regions if preferred. Connected candidate pixels are then grouped, with a minimum area defined in pixels.

\subsection{Combination}

A clump detected in one filter is linked to a clump in another filter when their pixels overlap by a minimum fraction defined by the user. These links form a graph whose connected components are the multi-filter counterparts of each clump. Only clumps detected in at least a minimum number of filters (three by default) are kept, which helps suppress spurious detections from noise or artifacts in a single filter. The final mask of each clump is the union of its pixels over all filters in the data cube.

For each final clump, the package computes the area, the centroid and an effective radius $r_\mathrm{eff} = \sqrt{A/\pi}$ in arcsec and in kpc (given the redshift of the galaxy). The clumps can also be classified as belonging to the galaxy disk or lying outside it. In this case, a mask of the galaxy body is grown from the center by progressively lowering an intensity threshold, and a clump is classified as a disk clump when its centroid falls inside this mask. The clump masks can be saved as polygons in pixel and sky coordinates in GeoJSON files.

\subsection{Photometry}

The clump masks are transferred to the data cube in which the photometry will be measured through the sky coordinates of their pixels. It may be the same as the detection or a different one. In the latter case, the masks will be reprojected taking into account the difference in pixel scale between the cubes (which must already be astrometrically aligned, since \textsc{folklore} does not perform this correction).

The flux of each clump, in each filter, is the sum of the pixels inside its mask, after subtracting a local background estimated as the median in a ring around the clump, excluding pixels from other clumps. The uncertainty is estimated as $\sigma_\mathrm{bg} \sqrt{N_\mathrm{pix}}$, where $\sigma_\mathrm{bg}$ is the standard deviation of the background pixels and $N_\mathrm{pix}$ is the number of pixels in the clump aperture. Note that this approximation neglects spatial correlations introduced by image processing and may underestimate the photometric uncertainties. Finally, the fluxes are converted to Jy and arranged in a table ready for SED fitting.

\section{Conclusions}

As multi-band observations of galaxies become more frequent, \textsc{folklore} provides a framework for detecting star-forming clumps and measuring their photometry, combining the information from all available filters in a photometric data cube. This package has been used to detect clumps in jellyfish galaxies observed with HST and JWST \citep{wille_inprep}, but can be applied to detect clumps in other environments. \textsc{folklore} (v0.1.3) is available on \href{https://github.com/AndressaWille/folklore}{GitHub}, on PyPI (\texttt{folklore-clumps}), and on Zenodo
\citep[\href{https://doi.org/10.5281/zenodo.23668707}{DOI: 10.5281/zenodo.23668707};][]{folklore}.

\begin{acknowledgments}

AW acknowledges support from CAPES – Funding Code 001.
ACS acknowledges support from FAPERGS (grants 23/2551-0001832-2 and 24/2551-0001548-5), CNPq (grants 312940/2025-4, 445231/2024-6, and 404233/2024-4), and CAPES (grant 88887.004427/2024-00). 

The name of the \textsc{folklore} package was inspired by the Taylor Swift's album and by the idea that the history of star formation is ``passed down like folk songs'' \citep{swift2020} across generations of galaxies. 

The authors used generative AI (Claude Opus 5.5, GPT-6) assistants for programming support. The authors take full responsibility for the content of this work.

\end{acknowledgments}

\facilities{HST, JWST.}

\software{astropy
\citep{2013A&A...558A..33A,2018AJ....156..123A,2022ApJ...935..167A},
          networkx \citep{networkx},
          shapely \citep{shapely},
          geopandas \citep{geopandas},
          matplotlib \citep{2007CSE.....9...90H}.
          }

\bibliography{folklore}{}

@ARTICLE{elmegreen2021,
       author = {{Elmegreen}, Debra Meloy and {Elmegreen}, Bruce G. and {Whitmore}, Bradley C. and {Chandar}, Rupali and {Calzetti}, Daniela and {Lee}, Janice C. and {White}, Richard and {Cook}, David and {Ubeda}, Leonardo and {Mok}, Angus and {Linden}, Sean T.},
        title = "{A Comparison of Star-forming Clumps and Tidal Tails in Local Mergers and High-redshift Galaxies}",
      journal = {\apj},
         year = 2021,
        month = feb,
       volume = {908},
       number = {2},
          eid = {121},
        pages = {121},
          doi = {10.3847/1538-4357/abd541},
archivePrefix = {arXiv},
       eprint = {2012.10765},
 primaryClass = {astro-ph.GA},
       adsurl = {https://ui.adsabs.harvard.edu/abs/2021ApJ...908..121E}
}

@ARTICLE{messa2024,
       author = {{Messa}, Matteo and {Dessauges-Zavadsky}, Miroslava and {Adamo}, Angela and {Richard}, Johan and {Claeyssens}, Ad{\'e}la{\"\i}de},
        title = "{Properties of the brightest young stellar clumps in extremely lensed galaxies at redshifts 4 to 5}",
      journal = {\mnras},
         year = 2024,
        month = apr,
       volume = {529},
       number = {3},
        pages = {2162-2179},
          doi = {10.1093/mnras/stae565},
archivePrefix = {arXiv},
       eprint = {2402.14920},
 primaryClass = {astro-ph.GA},
       adsurl = {https://ui.adsabs.harvard.edu/abs/2024MNRAS.529.2162M}
}

@ARTICLE{delavega2026,
       author = {{de la Vega}, Alexander and {Mobasher}, Bahram and {Sattari}, Zahra and {Chartab}, Nima and {Manesh}, Faezeh and {Sharei}, Niloofar},
        title = "{The Fraction of Clumpy Galaxies in JADES Over 2 < z < 9}",
      journal = {\apj},
         year = 2026,
        month = jul,
       volume = {1005},
       number = {2},
          eid = {169},
        pages = {169},
          doi = {10.3847/1538-4357/ae7b26},
archivePrefix = {arXiv},
       eprint = {2508.14972},
 primaryClass = {astro-ph.GA},
       adsurl = {https://ui.adsabs.harvard.edu/abs/2026ApJ..1005..169D}
}

@ARTICLE{shibuya2016,
       author = {{Shibuya}, Takatoshi and {Ouchi}, Masami and {Kubo}, Mariko and {Harikane}, Yuichi},
        title = "{Morphologies of \raisebox{-0.5ex}\textasciitilde190,000 Galaxies at z = 0-10 Revealed with HST Legacy Data. II. Evolution of Clumpy Galaxies}",
      journal = {\apj},
         year = 2016,
        month = apr,
       volume = {821},
       number = {2},
          eid = {72},
        pages = {72},
          doi = {10.3847/0004-637X/821/2/72},
archivePrefix = {arXiv},
       eprint = {1511.07054},
 primaryClass = {astro-ph.GA},
       adsurl = {https://ui.adsabs.harvard.edu/abs/2016ApJ...821...72S}
}

@article{adams2025,
doi = {10.3847/1538-4357/ad7119},
url = {https://doi.org/10.3847/1538-4357/ad7119},
year = {2025},
month = {jan},
publisher = {The American Astronomical Society},
volume = {979},
number = {2},
pages = {118},
author = {Adams, Dominic and Dickinson, Hugh and Fortson, Lucy and Mantha, Kameswara and Mehta, Vihang and Popp, Jürgen and Scarlata, Claudia and Lintott, Chris and Simmons, Brooke and Walmsley, Mike},
title = {The Prevalence of Star-forming Clumps as a Function of Environmental Overdensity in Local Galaxies},
journal = {The Astrophysical Journal},
}

@ARTICLE{poggianti2019,
       author = {{Poggianti}, Bianca M. and {Gullieuszik}, Marco and {Tonnesen}, Stephanie and {Moretti}, Alessia and {Vulcani}, Benedetta and {Radovich}, Mario and {Jaff{\'e}}, Yara and {Fritz}, Jacopo and {Bettoni}, Daniela and {Franchetto}, Andrea and {Fasano}, Giovanni and {Bellhouse}, Callum and {Omizzolo}, Alessandro},
        title = "{GASP XIII. Star formation in gas outside galaxies}",
      journal = {\mnras},
         year = 2019,
        month = feb,
       volume = {482},
       number = {4},
        pages = {4466-4502},
          doi = {10.1093/mnras/sty2999},
archivePrefix = {arXiv},
       eprint = {1811.00823},
 primaryClass = {astro-ph.GA},
       adsurl = {https://ui.adsabs.harvard.edu/abs/2019MNRAS.482.4466P}
}

@ARTICLE{thilker2022,
       author = {{Thilker}, David A. and {Whitmore}, Bradley C. and {Lee}, Janice C. and {Deger}, Sinan and {Chandar}, Rupali and {Larson}, Kirsten L. and {Hannon}, Stephen and {Ubeda}, Leonardo and {Dale}, Daniel A. and {Glover}, Simon C.~O. and {Grasha}, Kathryn and {Klessen}, Ralf S. and {Kruijssen}, J.~M. Diederik and {Rosolowsky}, Erik and {Schruba}, Andreas and {White}, Richard L. and {Williams}, Thomas G.},
        title = "{PHANGS-HST: new methods for star cluster identification in nearby galaxies}",
      journal = {\mnras},
         year = 2022,
        month = jan,
       volume = {509},
       number = {3},
        pages = {4094-4127},
          doi = {10.1093/mnras/stab3183},
archivePrefix = {arXiv},
       eprint = {2106.13366},
 primaryClass = {astro-ph.GA},
       adsurl = {https://ui.adsabs.harvard.edu/abs/2022MNRAS.509.4094T}
}

@ARTICLE{sattari2023,
       author = {{Sattari}, Zahra and {Mobasher}, Bahram and {Chartab}, Nima and {Kelson}, Daniel D. and {Teplitz}, Harry I. and {Rafelski}, Marc and {Grogin}, Norman A. and {Koekemoer}, Anton M. and {Wang}, Xin and {Windhorst}, Rogier A. and {Alavi}, Anahita and {Prichard}, Laura and {Sunnquist}, Ben and {Gardner}, Jonathan P. and {Gawiser}, Eric and {Hathi}, Nimish P. and {Hayes}, Matthew J. and {Ji}, Zhiyuan and {Mehta}, Vihang and {Robertson}, Brant E. and {Scarlata}, Claudia and {Yung}, L.~Y. Aaron and {Conselice}, Christopher J. and {Dai}, Y. Sophia and {Guo}, Yicheng and {Lucas}, Ray A. and {Martin}, Alec and {Ravindranath}, Swara},
        title = "{Fraction of Clumpy Star-forming Galaxies at 0.5 {\ensuremath{\leq}} z {\ensuremath{\leq}} 3 in UVCANDELS: Dependence on Stellar Mass and Environment}",
      journal = {\apj},
         year = 2023,
        month = jul,
       volume = {951},
       number = {2},
          eid = {147},
        pages = {147},
          doi = {10.3847/1538-4357/acd5d6},
archivePrefix = {arXiv},
       eprint = {2305.09021},
 primaryClass = {astro-ph.GA},
       adsurl = {https://ui.adsabs.harvard.edu/abs/2023ApJ...951..147S}
}

@ARTICLE{kalita2025,
       author = {{Kalita}, Boris S. and {Suzuki}, Tomoko L. and {Kashino}, Daichi and {Silverman}, John D. and {Daddi}, Emanuele and {Ho}, Luis C. and {Ding}, Xuheng and {Mercier}, Wilfried and {Faisst}, Andreas L. and {Sheth}, Kartik and {Valentino}, Francesco and {Puglisi}, Annagrazia and {Saito}, Toshiki and {Kakkad}, Darshan and {Ilbert}, Olivier and {Khostovan}, Ali Ahmad and {Liu}, Zhaoxuan and {Tanaka}, Takumi and {Magdis}, Georgios and {Zavala}, Jorge A. and {Tan}, Qinghua and {Kartaltepe}, Jeyhan S. and {Yang}, Lilan and {Koekemoer}, Anton M. and {McKinney}, Jed and {Robertson}, Brant E. and {Jin}, Shuowen and {Hayward}, Christopher C. and {Hirschmann}, Michaela and {Franco}, Maximilien and {Shuntov}, Marko and {Gozaliasl}, Ghassem and {Kaminsky}, Aidan and {Rich}, R. Michael},
        title = "{Clumps as multiscale structures in cosmic noon galaxies}",
      journal = {\mnras},
         year = 2025,
        month = jan,
       volume = {536},
       number = {3},
        pages = {3090-3111},
          doi = {10.1093/mnras/stae2781},
archivePrefix = {arXiv},
       eprint = {2501.03328},
 primaryClass = {astro-ph.GA},
       adsurl = {https://ui.adsabs.harvard.edu/abs/2025MNRAS.536.3090K}
}

@ARTICLE{giunchi2023-1,
       author = {{Giunchi}, Eric and {Gullieuszik}, Marco and {Poggianti}, Bianca M. and {Moretti}, Alessia and {Werle}, Ariel and {Scarlata}, Claudia and {Zanella}, Anita and {Vulcani}, Benedetta and {Calzetti}, Daniela},
        title = "{HST Imaging of Star-forming Clumps in Six GASP Ram-pressure-stripped Galaxies}",
      journal = {\apj},
         year = 2023,
        month = jun,
       volume = {949},
       number = {2},
          eid = {72},
        pages = {72},
          doi = {10.3847/1538-4357/acc5ee},
archivePrefix = {arXiv},
       eprint = {2302.10615},
 primaryClass = {astro-ph.GA},
       adsurl = {https://ui.adsabs.harvard.edu/abs/2023ApJ...949...72G}
}

@ARTICLE{lassen2025,
       author = {{Lassen}, Augusto E. and {Chies-Santos}, Ana L. and {Riffel}, Rogerio and {Johnston}, Evelyn J. and {Carrasco}, Eleazar R. and {H{\"a}u{\ss}ler}, Boris and {Azevedo}, Gabriel M. and {Gomes}, Jean M. and {Riffel}, Rogemar A. and {Werle}, Ariel and {Machado}, Rubens E.~G. and {Ruschel-Dutra}, Daniel},
        title = "{Investigating the clumpy star formation in an interacting dwarf irregular galaxy}",
      journal = {\mnras},
         year = 2025,
        month = aug,
       volume = {541},
       number = {2},
        pages = {1028-1047},
          doi = {10.1093/mnras/staf1049},
archivePrefix = {arXiv},
       eprint = {2506.21335},
 primaryClass = {astro-ph.GA},
       adsurl = {https://ui.adsabs.harvard.edu/abs/2025MNRAS.541.1028L}
}

@ARTICLE{2013A&A...558A..33A,
       author = {{Astropy Collaboration} and {Robitaille}, Thomas P. and
         {Tollerud}, Erik J. and {Greenfield}, Perry and {Droettboom}, Michael and
         {Bray}, Erik and {Aldcroft}, Tom and {Davis}, Matt and
         {Ginsburg}, Adam and {Price-Whelan}, Adrian M. and
         {Kerzendorf}, Wolfgang E. and {Conley}, Alexander and {Crighton}, Neil and
         {Barbary}, Kyle and {Muna}, Demitri and {Ferguson}, Henry and
         {Grollier}, Fr{\'e}d{\'e}ric and {Parikh}, Madhura M. and
         {Nair}, Prasanth H. and {Unther}, Hans M. and {Deil}, Christoph and
         {Woillez}, Julien and {Conseil}, Simon and {Kramer}, Roban and
         {Turner}, James E.~H. and {Singer}, Leo and {Fox}, Ryan and
         {Weaver}, Benjamin A. and {Zabalza}, Victor and {Edwards}, Zachary I. and
         {Azalee Bostroem}, K. and {Burke}, D.~J. and {Casey}, Andrew R. and
         {Crawford}, Steven M. and {Dencheva}, Nadia and {Ely}, Justin and
         {Jenness}, Tim and {Labrie}, Kathleen and {Lim}, Pey Lian and
         {Pierfederici}, Francesco and {Pontzen}, Andrew and {Ptak}, Andy and
         {Refsdal}, Brian and {Servillat}, Mathieu and {Streicher}, Ole},
        title = "{Astropy: A community Python package for astronomy}",
      journal = {\aap},
         year = "2013",
        month = "Oct",
       volume = {558},
          eid = {A33},
        pages = {A33},
          doi = {10.1051/0004-6361/201322068},
archivePrefix = {arXiv},
       eprint = {1307.6212},
 primaryClass = {astro-ph.IM},
       adsurl = {https://ui.adsabs.harvard.edu/abs/2013A&A...558A..33A}
}

@ARTICLE{2007CSE.....9...90H,
       author = {{Hunter}, John D.},
        title = "{Matplotlib: A 2D Graphics Environment}",
      journal = {Computing in Science and Engineering},
         year = 2007,
        month = jan,
       volume = {9},
       number = {3},
        pages = {90-95},
          doi = {10.1109/MCSE.2007.55},
       adsurl = {https://ui.adsabs.harvard.edu/abs/2007CSE.....9...90H}
}

@software{folklore,
  author = {Wille, Andressa},
  title = {FOLKLORE},
  version = {0.1.3},
  year = {2026},
  doi = {10.5281/zenodo.23668707}
}

@misc{swift2020,
  author = {{Swift}, Taylor},
  howpublished = {\textit{seven}, track 7 on \textit{folklore} (Republic Records)},
  year = {2020}
}
\bibliographystyle{aasjournalv7}

\end{document}